\documentclass[pdflatex,sn-nature]{sn-jnl}

\usepackage{graphicx}%
\usepackage{multirow}%
\usepackage{amsmath,amssymb,amsfonts}%
\usepackage{amsthm}%
\usepackage{mathrsfs}%
\usepackage[title]{appendix}%
\usepackage{xcolor}%
\usepackage{textcomp}%
\usepackage{manyfoot}%
\usepackage{booktabs}%
\usepackage{algorithm}%
\usepackage{algorithmicx}%
\usepackage{algpseudocode}%
\usepackage{listings}%

\usepackage{floatpag}
\floatpagestyle{empty}

\begin{document}

\title[Why all of us should care about who leaves astronomy]{Why all of us should care about who leaves astronomy}

\author*[1,2]{\fnm{Ava} \sur{Polzin}}\email{apolzin@uchicago.edu}
\equalcont{These authors contributed equally to this work.}

\author*[3,4]{\fnm{Katherine E.} \sur{Whitaker}}\email{kwhitaker@astro.umass.edu}
\equalcont{These authors contributed equally to this work.}

\affil*[1]{\orgdiv{Department of Astronomy \& Astrophysics}, \orgname{University of Chicago}, \orgaddress{\city{Chicago}, \postcode{60637}, \state{IL}, \country{USA}}}

\affil*[2]{\orgdiv{Kavli Institute for Cosmological Physics}, \orgname{University of Chicago}, \orgaddress{\city{Chicago}, \postcode{60637}, \state{IL}, \country{USA}}}

\affil*[3]{\orgdiv{Department of Astronomy}, \orgname{University of Massachusetts}, \orgaddress{\city{Amherst}, \postcode{01003}, \state{MA}, \country{USA}}}

\affil*[4]{\orgdiv{Cosmic Dawn Center (DAWN)}, \orgname{University of Copenhagen}, \orgaddress{\city{Copenhagen}, \country{Denmark}}}

\abstract{

Attrition in astronomy is patterned, not random -- and so are the fixes. This Comment offers concrete recommendations on which people at all career stages can act to retain talent, drawing on the evidence from the Picture an Astronomer white paper.}

\maketitle

Talented researchers do not leave astronomy randomly, but in patterns with identifiable causes. Drawing on one established astronomer's account of nearly exiting the field, and the evidence-based, community-authored \href{https://pictureanastronomer.github.io}{Picture an Astronomer} white paper, we recommend here actionable interventions and clarify the role that individuals can have in establishing a healthier culture for all astronomers.

\section{Who (almost) leaves astronomy} 

\begin{figure}
    \centering
    \includegraphics[width=\linewidth]{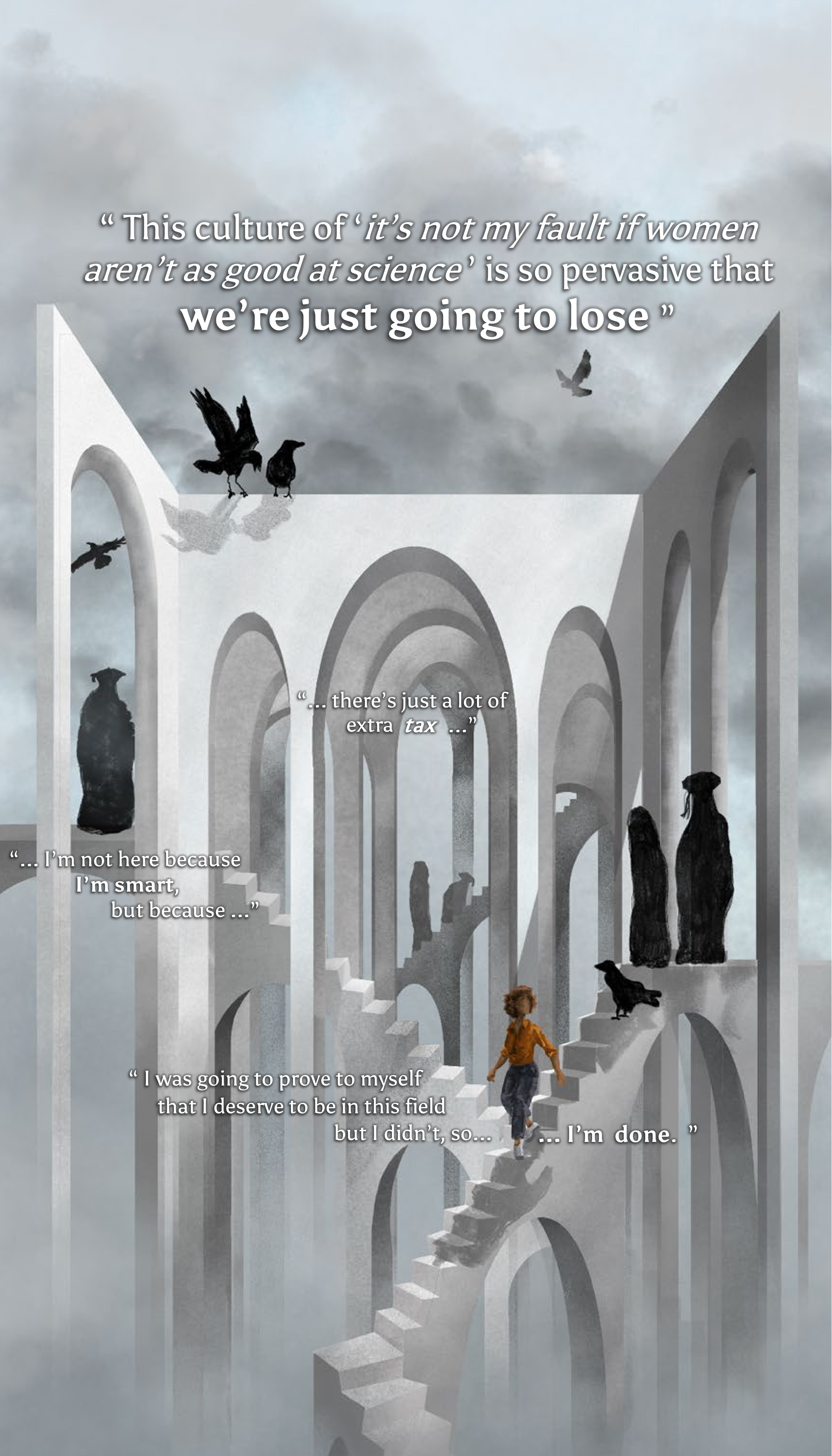}
    \caption{An early-career astronomer makes her way out of the field, surrounded by real quotes from women in our community about being presumed less capable and less deserving of their positions. This injurious and unfounded assumption, also directed at other underrepresented astronomers, holds that they were hired with a ``leg up'' or for their personality rather than their science.}
    \label{fig:stella1}
\end{figure}

A year into her first postdoc, the self-doubt Stella (not her real name) had carried since graduate school hardened into certainty that she had no future in astronomy (Figure \ref{fig:stella1}). 
She had not received the one prize fellowship on which she had staked her sense of belonging and instead took the only offer she received -- at an institute mentors warned against, where she watched a senior scientist routinely abuse colleagues, even those with tenure. Stella was miserable, polishing applications for consulting firms, when her PhD advisor talked her into trying the academic job market one more time. What neither she nor her advisor could have known is that a single letter, from a colleague who had volunteered to write it, had already damaged her job prospects that first cycle.  
She only learned this because a senior colleague, someone with no professional obligation to get involved, intervened, quietly flagging the letter and urging her to replace it.  Ultimately, sponsorship, not mentorship, saved her career because someone was willing to use what power they had on her behalf, unasked \citep{Hewlett.etal.2011}. That next cycle, Stella got the prize fellowship and two faculty offers.

Continuing in the field also meant unlearning what graduate school taught her about credibility. Well-meaning professors had spent years coaching Stella toward self-erasure. She was told not to smile so much, it reads as flirtation, not intelligence; wear something less attention-grabbing; keep talks serious and skip the jokes, so people focus on the science. She complied for years, having been told that was what surviving and being marketable looked like. When Stella finally gave a talk as her authentic self, it landed better than any of the unnaturally serious ones had.

\begin{figure}
    \centering
    \includegraphics[width=\linewidth]{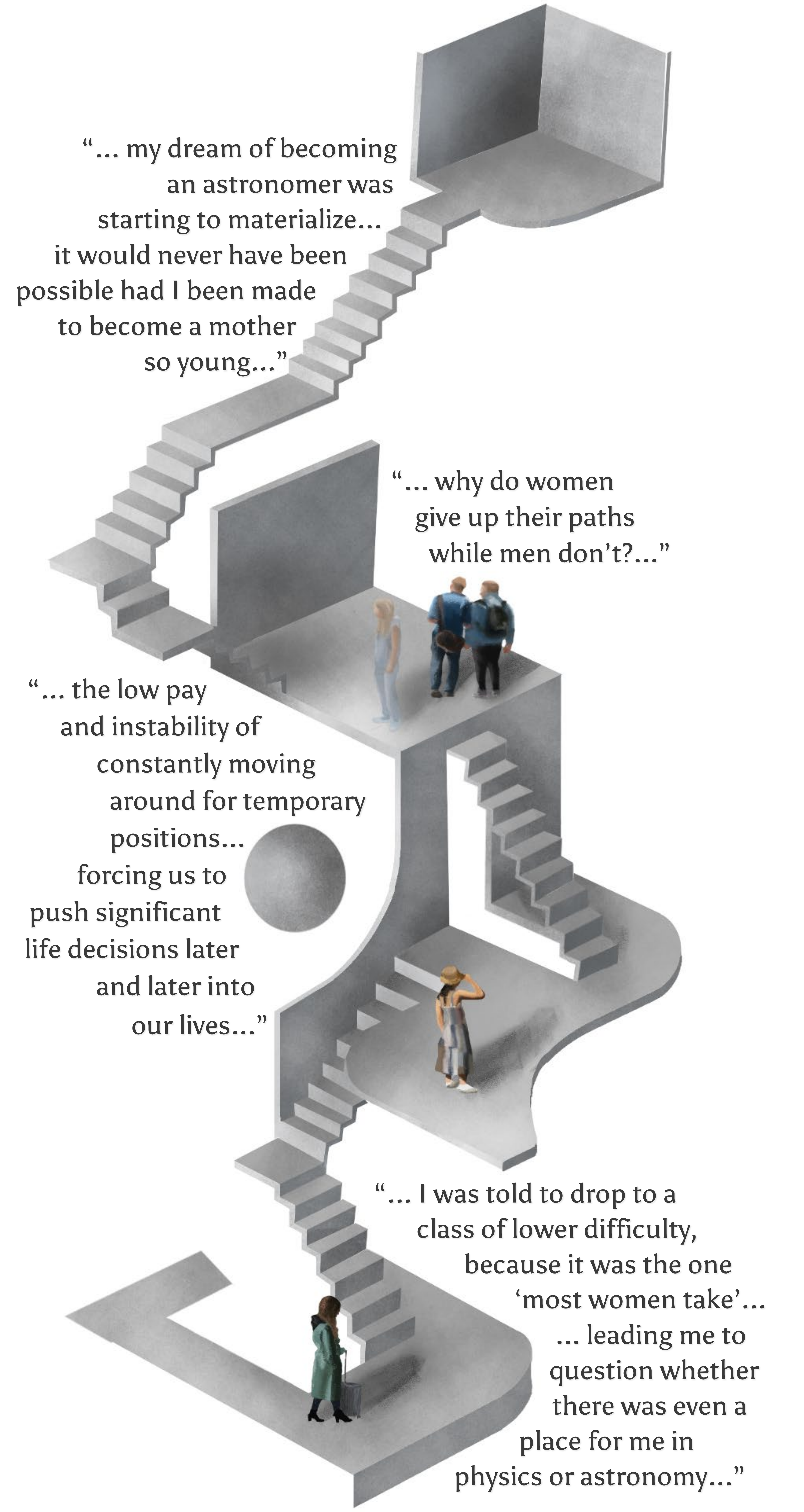}
    \caption{Trained astronomers leave the field at consistent inflection points for well-defined reasons with similarly well-defined solutions. We solicited input from the larger community about what their inflection points looked like, summarized here in representative pull quotes.}
    \label{fig:barriers}
\end{figure}

Unfortunately, so many members of our community know Stella’s experiences all too well, having lived similar challenges themselves. The moment of loss could just as easily have come -- and has come for so many people -- from one too many diminishing comments absorbed in a meeting, being left off the invitation to join a gathering where a decision was made, or simply lacking a partner able to drop everything to follow to whatever job came next. While the triggers differ, the pattern does not. Attrition happens at consistent, identifiable inflection points \citep[][their Chapter 3; see also Figure \ref{fig:barriers}]{NAS.2007}, and the decision to remain in the field often hinges on who does (or does not) have someone advocating for them when it counts. Beyond sponsorship, there are a myriad of behaviors and structures that influence the decision to stay in academia.
What keeps someone in the field may be a mentor, a specific intervention, a policy, or simply stubbornness.

Academia will always shed talent, as there are far fewer permanent positions than trained scientists, but that scarcity does not explain \textit{who} leaves. Attrition falls disproportionately on women and other underrepresented groups for identified reasons \citep[e.g.,][]{Spoon.etal.2023}. The rest of this Comment focuses on who is positioned to act and what, concretely, that action looks like.

\section{Where these recommendations originate}

In March 2025, more than 200 astronomers convened for a hybrid-format symposium as part of the \href{https://pictureanastronomer.github.io}{Picture an Astronomer} initiative, tasked jointly with sharing science and examining why women continue to disproportionately leave astrophysics despite matching their male peers in demonstrated performance. Although the white paper that resulted \citep{Polzin.Whitaker.etal.2025} is centered on the retention of women, most of its recommendations target structural problems that also drive attrition among other underrepresented groups.  The white paper is not the work of a small committee -- it includes more than 80 co-authors across dozens of institutions on four continents, spanning career stages from students to full professors, alongside postdocs, research scientists, and educators -- and is full of guidance that benefits astronomy by cultivating a healthier culture that promotes \textit{everyone's} full and continued participation in the science. Each section grew organically out of small-group discussions during and after the symposium, where participants combined their own professional experience with a close reading of the peer-reviewed literature on bias, attrition, and workplace climate. That grounding matters for how the reader processes the following recommendations shared here. Let us be explicit -- this is not an advocacy document assembled by outside consultants; it is, as noted in Professor C. Megan Urry's foreword in the Picture an Astronomer white paper \citep[][]{Polzin.Whitaker.etal.2025}, the product of scientists who ``examined the evidence, summarized the trends, and now... point the way forward.'' Critically, the scientists writing these recommendations are the same people who hire, advise, and are advised within the field, which is also why the actions below are organized by who, specifically, is best positioned to carry them out.

\section{A call to action}

\begin{figure}
    \centering
    \includegraphics[width=\linewidth]{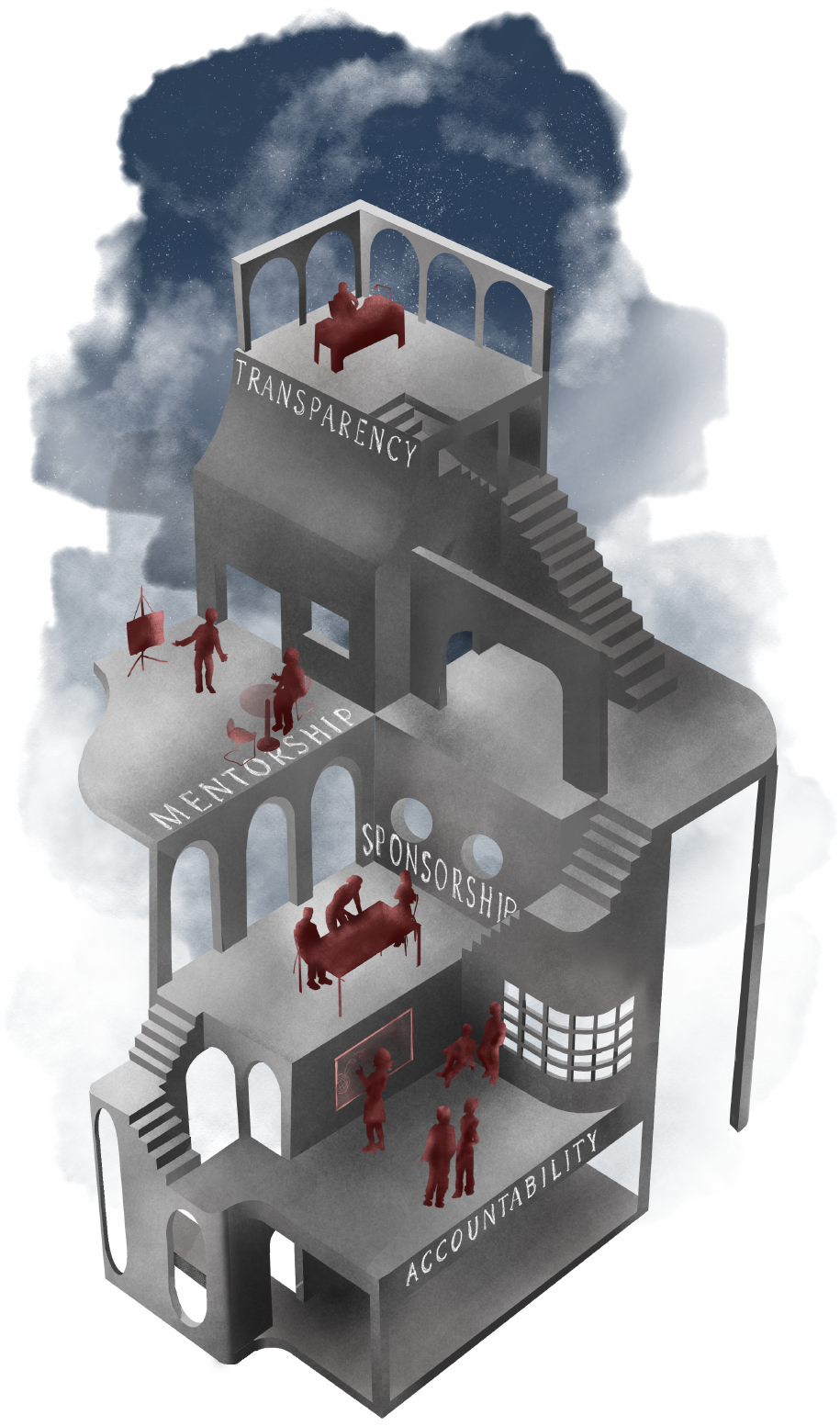}
    \caption{ 
    Small changes 
    at the individual, departmental, and institutional levels can dramatically impact the trajectory of people's careers. Accountability, sponsorship, mentorship, and transparency are depicted as the floors that support academics.}
    \label{fig:recommendations}
\end{figure}

Retaining talented researchers in astrophysics, across gender, career stage, and background, will not come from individual goodwill alone; it requires decisions made, or avoided, at every level of the profession (Figure \ref{fig:recommendations}). Pragmatically, facilitating change is dependent upon who actually has the power to take action.  Thus, we organize the recommendations into four tiers of authority: institutions, department leadership, advisors/instructors, and everyone, because even readers without formalised positions of power still have real leverage. Such a call to action means that no reader can treat retention as someone else's problem.

\textbf{Institutions} set the policies and infrastructure within which departments operate, so some inequities cannot be fixed without their support. Institutional policies, not departmental ones, establish important safeguards. These include:
\begin{itemize}
    \item tenure-clock and appointment time extensions following parental leave \citep[][see Section 6.3.5]{Polzin.Whitaker.etal.2025};
    \item employee (rather than fellowship) status for postdocs and graduate students necessary for accessing standard labor protections \citep[][see Sections 6.3.5 and 11.4]{Polzin.Whitaker.etal.2025};
    \item disability and accessibility accommodations \citep[][see Sections 8.4 and 11.4]{Polzin.Whitaker.etal.2025}.
\end{itemize}
HR support staff need to know which leave policies apply to the various appointments (a surprisingly common point of failure) and should be looped into hiring early enough to answer candidate questions directly and in confidence \citep[][see Section 6.3.1]{Polzin.Whitaker.etal.2025}.

Reporting mechanisms for bullying and harassment are similarly an institutional responsibility \citep[][see Section 7.2]{Polzin.Whitaker.etal.2025}. Institutions can readily implement:
\begin{itemize}
    \item enforceable codes of conduct;
    \item protected databases that track repeated incidents even across leadership turnover;
    \item mandated reporter and student/employee protection training;
    \item standardized onboarding that includes how to report bullying or harassment.
\end{itemize}

Institutional responsibility also encompasses professional societies, such as the American Astronomical Society, the European Astronomical Society, and the International Astronomical Union. Community-scale institutions have the standing to build infrastructure no single department could sustain alone \citep[][see Sections 7.2 and 11.6]{Polzin.Whitaker.etal.2025} such as maintaining one centralized list of existing equity programs and resources, widely accessible to the field. Professional societies can also provide reporting channels outside of any one institution, which can be useful when the person being reported holds power, and any internal complaint would be handled by that person's colleagues or superiors. Standardized guidance that follows people as they move between jobs further supports equity and transparency and avoids reliance on an ad hoc patchwork of policies to create a supportive climate. That said, institutions are also subject to shifts in policy and society that narrow what's possible. However, this is a constraint on capacity, not a justification for what goes untried. 

The day-to-day machinery of academic life is controlled by \textbf{department leadership}, most notably the chair, but also hiring committees and the administrative bodies that set departmental policy.  While this tier is not defined by an individual faculty member acting alone, several of the most effective interventions require nothing more than that leadership's will. For instance, it has been shown that even with identical application materials, women and people of color are rated as less hireable than their white male counterparts \citep[][]{Moss-Racusin.etal.2012, Eaton.etal.2020}; potential bias -- conscious or unconscious -- in how letters of recommendation are written and read may exacerbate the concern \citep[e.g.,][]{Dutt.etal.2016}. 
We recommend that department leadership:
\begin{itemize}
    \item employ standardized rubrics, applied consistently across candidates, and a phased process that evaluates research before considering letters of recommendation to help reduce the potential for bias \citep[][see Section 3.3]{Polzin.Whitaker.etal.2025};
    \item provide training on which questions are illegal to ask that includes everyone with interview contact, including faculty, postdocs, HR, and students \citep[][see Section 6.3.1]{Polzin.Whitaker.etal.2025};
    \item freely share leave policies, protections, and benefits with every candidate before an interview, so individuals are not forced to reveal the specifics of their circumstances to get basic information.
\end{itemize}

Departmental service, the committee and climate-survey work that keeps a department running, is disproportionately absorbed by women; not because they volunteer more, but because they are asked more and decline less \citep[][see also Section 5.4 of \citenum{Polzin.Whitaker.etal.2025}]{Misra.etal.2011, OMeara.etal.2017}. Departments can counter this directly \citep[][see Sections 3.3, 5.4, and 11.6]{Polzin.Whitaker.etal.2025} by:
\begin{itemize}
    \item publishing workload statistics showing minimum, average, and heavy service loads;
    \item assigning baseline duties by rotation rather than informal request;
    \item letting early volunteers claim preferred tasks so that weaponized incompetence does not push work onto the most agreeable people in the room.
\end{itemize}

Departments can also regularly revisit climate surveys, secure on-campus childcare spots for graduate students and postdocs (not just faculty), and establish clear, homogeneous policies for medical and parental leave for everyone \citep[][see Sections 6.3.3 and 11.4]{Polzin.Whitaker.etal.2025}.  A healthy community is founded upon general transparency. When departments disclose salary ranges, negotiable resources, and award and job opportunities widely, rather than through informal networks that quietly exclude people, it becomes harder to hide inequities \citep[][see Sections 5.2 and 11.3]{Polzin.Whitaker.etal.2025}. A department chair can institute a living workload dashboard or establish a leave policy packet now -- no waiting is required. 

\textbf{Individual faculty, working as advisors, instructors, and within research collaborations}, shape the daily experience of the people who work for and with them, often more than any written policy does. Astronomers and physicists are trained to work with data, not people, but mentorship should not be left to instinct. Because women are less likely to receive authorship credit \citep{Ross.etal.2022} or be included in collaborations \citep{Joyce.etal.2022}, and their work is less often promoted through citations \citep[e.g.,][]{Caplar.etal.2017, Teich.etal.2022} and press \citep{Vasarhelyi.etal.2021}, how scientists assign credit within their own groups and collaborations matters. Individuals can:
\begin{itemize}
    \item hold regular, structured check-ins that surface expectations on both sides of the advisor-trainee relationship to catch implicit bias before it hardens into an injurious pattern \citep[][see Sections 3.3 and 11.2]{Polzin.Whitaker.etal.2025};
    \item treat anti-bias and mentor training as ongoing practice, such as a recurring seminar or collaborative discussion group, not a single workshop that is easy to skip and easier to forget \citep[][see Section 5.3]{Polzin.Whitaker.etal.2025};
    \item reflect on how credit is assigned in their group: who is offered authorship, whose contributions are described as ``exceptional'' versus ``hardworking,'' and whether letters of recommendation reproduce gendered language the field has spent a decade trying to unlearn \citep[][see Sections 5.3 and 11.3]{Polzin.Whitaker.etal.2025};
    \item advocate with conference organizing committees for accessible venues and childcare policies 
    \citep[][see Sections 7.2 and 9.2]{Polzin.Whitaker.etal.2025};
    \item reward clear communication of research to varied audiences as a professional-development priority 
    \citep[][see Sections 3.3 and 11.6]{Polzin.Whitaker.etal.2025}.
\end{itemize}

Teaching pedagogy is similarly an instructor-level lever, not just a departmental one. Adopting active-learning methods, transparent rubrics, and flexible assessment formats measurably narrows achievement gaps \citep[][]{Theobald.etal.2020}, but acting on that evidence is done at the instructors' discretion \citep[][see Sections 10.2 and 11.2]{Polzin.Whitaker.etal.2025}. Both instructors and advisors set expectations around availability and meeting schedules. Small changes can go a long way, such as holding meetings within a 9 a.m.–2 p.m. window where possible, recording what happens outside it, and stating reasonable availability expectations to incoming students explicitly rather than leaving them to inference \citep[][see Section 6.3.2]{Polzin.Whitaker.etal.2025}.

\textbf{Everyone}, including readers who feel they lack positions of power, can advocate for implementation of these recommendations. None of the ideas described here are self-executing, and every change described in this Comment can start with someone, often without formal authority, asking for it. You can:
\begin{itemize}
    \item push a specific recommendation onto your departmental agenda;
    \item organize a discussion group around a known issue; 
    \item explicitly ask your advisor about credit and availability expectations;
    \item decline service you were asked for informally rather than assigned; 
    \item simply call the \href{https://pictureanastronomer.github.io/whitepaper}{Picture an Astronomer best-practices cheat sheets} to the attention of your department chair. 
\end{itemize}
Passing the buck has let these problems persist for decades. Being specific about who can act on each recommendation, and grounding that action in evidence-based approaches, is a concrete step toward enabling everyone's full participation in our discipline. Such an approach also ensures that we hold each other accountable for improving the culture of academic astrophysics. 

\section{Why all of us should care}

Why should this matter to a reader who has never felt excluded from astronomy? Because attrition is not a personnel problem, it is a scientific one. Every researcher who leaves the field for reasons that have nothing to do with their science (e.g., a hostile advisor, an unwritten expectation, a sabotaged letter nobody caught in time) is a research program that never gets built, a dataset never analyzed, a student never trained. Astronomy already competes for talent against industries that pay more and demand less; it cannot also afford to lose early-career people to conditions that a code of conduct, a transparent leave policy, or a guaranteed childcare spot could fix. Because the causes of non-competitive attrition are patterned rather than random, the fixes are not zero-sum. Transparent hiring practices, explicit service expectations, and enforcing codes of conduct do not cost anyone their place in the field, they remove the arbitrary reasons good scientists leave it \citep[][see Section 11]{Polzin.Whitaker.etal.2025}. These recommendations are not a favor to any one group, they are how the field keeps the people it has already spent a decade training, and they benefit everyone.

\begin{figure}
    \centering
    \includegraphics[width=\linewidth]{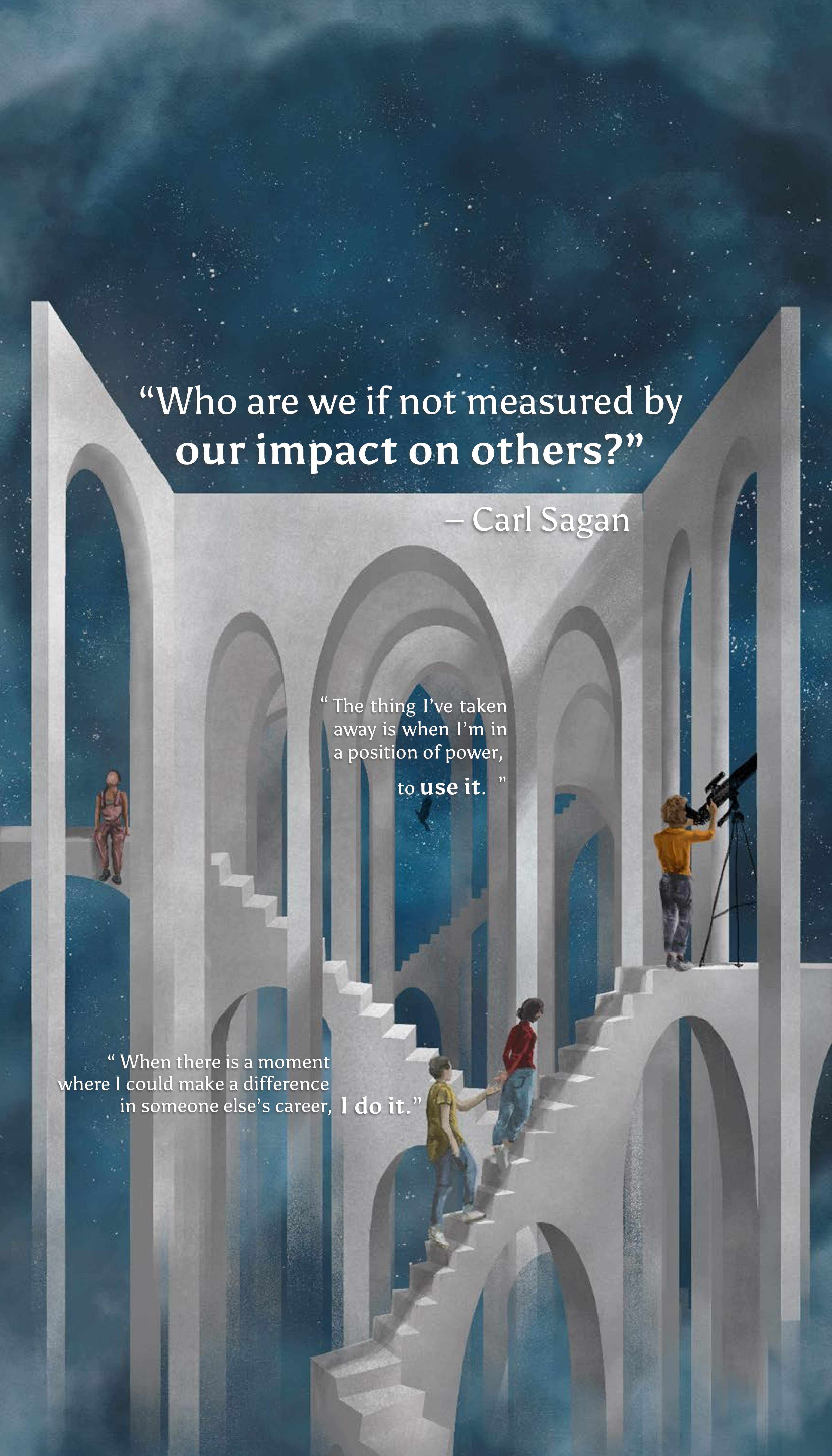}
    \caption{Sponsorship, often unseen, kept Stella in astronomy, and it changes the climate for everyone. Under clearing skies, those further along the climb toward discovery turn back for those behind them, framed by Stella’s own words and a quote from Carl Sagan.}
    \label{fig:stella2}
\end{figure}

\section{Back to Stella}

That same senior scientist, the one who was routinely abusive toward even tenured colleagues, publicly dismissed the idea that women were as capable in science, suggesting a culture that excluded women needed no fixing, since they did not belong to begin with. Even if he recognized (to his mind, anomalous) brilliance in Stella, recognition changes nothing on its own, least of all in a job market with innate cruelty built into it. Colleagues who should be supporting each other are instead pitted against one another for a shrinking number of positions, each too precarious themselves to advocate for anyone else. 
What changed Stella's odds was someone further up the ladder, no longer competing for the same scarce seat and so actually able to expend their own professional capital on her behalf, unprompted. Sponsorship, not passive sympathy, ensured she did not leave, and she is now a tenured professor at a top-ranking research university. By her own account, she has since made a habit of paying it forward by `sponsoring' others in turn, watching for excellent colleagues about to be overlooked and using whatever standing she has to make sure they are not (Figure \ref{fig:stella2}). The field would have quietly lost her and every discovery she's made since, never knowing what it was missing. We do not have to keep trading brilliant scientists for the comfort of never fixing what drove them to the edge -- not if enough people, in the positions outlined above, choose to act.

\bmhead{Acknowledgments}

The authors thank Julie Malewicz for creating the beautiful illustrations accompanying this text. We thank the astronomers who shared their personal experiences with us, whether through individual interviews or our survey on career inflection points. Their willingness to speak openly, often about difficult and painful moments, made this Comment possible; to protect their anonymity, they are not named individually. KEW acknowledges the use of the AI tool Claude Sonnet 5 (Anthropic, 2026) for language refinement during manuscript preparation.

\section*{Declarations}

\begin{itemize}
 \item Funding: Funding for Picture an Astronomer was provided by the University of Chicago Women's Board with additional support from the Kavli Institute for Cosmological Physics.
\item Competing interests: The authors declare no competing interests.
 \end{itemize}


\begin{thebibliography}{10}
\expandafter\ifx\csname url\endcsname\relax
  \def\url#1{\burl{#1}}\fi
\expandafter\ifx\csname urlprefix\endcsname\relax\def\urlprefix{URL }\fi
\providecommand{\bibinfo}[2]{#2}
\providecommand{\eprint}[2][]{\url{#2}}
\providecommand{\doi}[1]{\url{https://doi.org/#1}}
\bibcommenthead

\bibitem{Hewlett.etal.2011}
\bibinfo{author}{Hewlett, S.}, \bibinfo{author}{Peraino, K.}, \bibinfo{author}{Sherbin, L.} \& \bibinfo{author}{Sumberg, K.}
\newblock \emph{\bibinfo{title}{The Sponsor Effect: Breaking Through the Last Glass Ceiling}}  (\bibinfo{publisher}{Harvard Business Review}, \bibinfo{address}{Cambridge, MA, USA}, \bibinfo{year}{2010}).

\bibitem{NAS.2007}
\bibinfo{author}{{National Academy of Sciences and National Academy of Engineering and Institute of Medicine}}.
\newblock \emph{\bibinfo{title}{Beyond Bias and Barriers: Fulfilling the Potential of Women in Academic Science and Engineering}}  (\bibinfo{publisher}{The National Academies Press}, \bibinfo{address}{Washington, DC}, \bibinfo{year}{2007}).

\bibitem{Spoon.etal.2023}
\bibinfo{author}{Spoon, K.} \emph{et~al.}
\newblock \emph{\bibinfo{journal}{Sci. Adv.}} \textbf{\bibinfo{volume}{9}}, \bibinfo{pages}{eadi2205} (\bibinfo{year}{2023}).

\bibitem{Polzin.Whitaker.etal.2025}
\bibinfo{author}{{Polzin}, A.} \emph{et~al.}
\newblock \bibinfo{title}{{Picture an Astronomer: Best Practices for Retaining Talent in Astrophysics}}.
\newblock \emph{\bibinfo{journal}{arXiv e-prints}} \bibinfo{pages}{arXiv:2512.24465} (\bibinfo{year}{2025}).

\bibitem{Moss-Racusin.etal.2012}
\bibinfo{author}{Moss-Racusin, C.~A.}, \bibinfo{author}{Dovidio, J.~F.}, \bibinfo{author}{Brescoll, V.~L.}, \bibinfo{author}{Graham, M.~J.} \& \bibinfo{author}{Handelsman, J.}
\newblock \emph{\bibinfo{journal}{Proc. Natl. Acad. Sci. U.S.A.}} \textbf{\bibinfo{volume}{109}}, \bibinfo{pages}{16474--16479} (\bibinfo{year}{2012}).

\bibitem{Eaton.etal.2020}
\bibinfo{author}{Eaton, A.~A.}, \bibinfo{author}{Saunders, J.~F.}, \bibinfo{author}{Jacobson, R.~K.} \& \bibinfo{author}{West, K.}
\newblock \emph{\bibinfo{journal}{Sex Roles}} \textbf{\bibinfo{volume}{82}}, \bibinfo{pages}{127--141} (\bibinfo{year}{2020}).

\bibitem{Dutt.etal.2016}
\bibinfo{author}{Dutt, K.}, \bibinfo{author}{Pfaff, D.~L.}, \bibinfo{author}{Bernstein, A.~F.}, \bibinfo{author}{Dillard, J.~S.} \& \bibinfo{author}{Block, C.~J.}
\newblock \emph{\bibinfo{journal}{Nat. Geosci.}} \textbf{\bibinfo{volume}{9}}, \bibinfo{pages}{805--808} (\bibinfo{year}{2016}).

\bibitem{Misra.etal.2011}
\bibinfo{author}{Misra, J.}, \bibinfo{author}{Lundquist, J.~H.}, \bibinfo{author}{Holmes, E.} \& \bibinfo{author}{Agiomavritis, S.}
\newblock \emph{\bibinfo{journal}{Academe}} \textbf{\bibinfo{volume}{97}}, \bibinfo{pages}{22--26} (\bibinfo{year}{2011}).

\bibitem{OMeara.etal.2017}
\bibinfo{author}{O'Meara, K.}, \bibinfo{author}{Kuvaeva, A.}, \bibinfo{author}{Nyunt, G.}, \bibinfo{author}{Waugaman, C.} \& \bibinfo{author}{Jackson, R.}
\newblock \emph{\bibinfo{journal}{Am. Educ. Res. J.}} \textbf{\bibinfo{volume}{54}}, \bibinfo{pages}{1154--1186} (\bibinfo{year}{2017}).

\bibitem{Ross.etal.2022}
\bibinfo{author}{Ross, M.~B.} \emph{et~al.}
\newblock \emph{\bibinfo{journal}{Nature}} \textbf{\bibinfo{volume}{608}}, \bibinfo{pages}{135--145} (\bibinfo{year}{2022}).

\bibitem{Joyce.etal.2022}
\bibinfo{author}{{Joyce}, M.}, \bibinfo{author}{{Tayar}, J.} \& \bibinfo{author}{{Lecoanet}, D.}
\newblock \emph{\bibinfo{journal}{Publ. Astron. Soc. Pac.}} \textbf{\bibinfo{volume}{134}}, \bibinfo{pages}{084503} (\bibinfo{year}{2022}).

\bibitem{Caplar.etal.2017}
\bibinfo{author}{{Caplar}, N.}, \bibinfo{author}{{Tacchella}, S.} \& \bibinfo{author}{{Birrer}, S.}
\newblock \emph{\bibinfo{journal}{Nat. Astron.}} \textbf{\bibinfo{volume}{1}}, \bibinfo{pages}{0141} (\bibinfo{year}{2017}).

\bibitem{Teich.etal.2022}
\bibinfo{author}{{Teich}, E.~G.} \emph{et~al.}
\newblock \emph{\bibinfo{journal}{Nat. Phys.}} \textbf{\bibinfo{volume}{18}}, \bibinfo{pages}{1161--1170} (\bibinfo{year}{2022}).

\bibitem{Vasarhelyi.etal.2021}
\bibinfo{author}{V{\'a}s{\'a}rhelyi, O.}, \bibinfo{author}{Zakhlebin, I.}, \bibinfo{author}{Milojevi{\'c}, S.} \& \bibinfo{author}{Horv{\'a}t, E.-{\'A}.}
\newblock \emph{\bibinfo{journal}{Proc. Natl. Acad. Sci. U.S.A.}} \textbf{\bibinfo{volume}{118}}, \bibinfo{pages}{e2102945118} (\bibinfo{year}{2021}).

\bibitem{Theobald.etal.2020}
\bibinfo{author}{Theobald, E.~J.} \emph{et~al.}
\newblock \emph{\bibinfo{journal}{Proc. Natl. Acad. Sci. U.S.A.}} \textbf{\bibinfo{volume}{117}}, \bibinfo{pages}{6476--6483} (\bibinfo{year}{2020}).

\end{thebibliography}
\end{document}